\documentclass[geosciences,article,accept,moreauthors]{Definitions/mdpi} 
\firstpage{1} 
\pubvolume{1}
\issuenum{1}
\articlenumber{0}
\pubyear{2026}
\copyrightyear{2026}
\externaleditor{~} 
\datereceived{ } 
\daterevised{ } 
\dateaccepted{ } 
\datepublished{ } 

\usepackage[T1]{fontenc}
\usepackage{xcolor}
\usepackage{amsmath}
\usepackage{graphicx}

\definecolor{rkka}{RGB}{219,66,32}

\Title{Solivagant Planets with Moons as Interstellar Vessels of Life}

\Author{Valeri 
\hl{} 
 V. Makarov $^{*}$\orcidA{}}

\AuthorNames{Valeri V. Makarov}

\address[1]{%
United States Naval Observatory, 3450 Massachusetts Ave. NW, Washington, DC {20392,} 
 USA; valeri.makarov@gmail.com 
}

\abstract{Theory and observations suggest that a large number of solivagant (free-floating) planets roam the Galaxy without being gravitationally attached to any host star. Planets detached through stellar mass loss or ejected by more massive peers can retain gravitationally bound moons. It is shown in this study that the tidal dissipation of orbital and librational energy in such a moon can keep a layer of liquid water warm beneath an insulating ice crust, with no input from stellar radiation. The two principal sources of this energy are quantified: the circularization of the moon's eccentric orbit and the despinning of the planet's rapid primordial rotation. The heat fluxes are comparable to those that sustain the subsurface oceans of Enceladus and Europa, maintainable over a large fraction of the age of the Galaxy. In contrast to previous models of exomoons around free-floating planets, this habitat requires no thick CO$_2$- or hydrogen-dominated atmosphere, because the water is confined to a subsurface ocean, closely resembling the icy moons of the outer Solar System. Such a dark, high-pressure ocean in contact with a warm, chemically reactive rocky floor is similar to some of the most robust habitats known on Earth, populated by chemosynthetic extremophiles and deep-sea piezophiles that thrive without sunlight. A solivagant planet carrying such a biosphere could act as a mobile, self-heated, and well-shielded vessel of life. If later captured into a young star-forming region, it could contaminate protoplanetary disks and nascent planets with these rogue ecosystems, offering a planet-scale route to interstellar panspermia.}

\keyword{{planets and satellites;} 
 dynamical evolution and stability; numerical methods; celestial mechanics; planet--moon interactions}

\begin{document}

\section{Introduction\label{sec1}}

All Solar system planets have single or multiple moons except Mercury and Venus. (There is, however, an indication that Venus had a retrograde moon which in the course of tidal descent reversed the direction of Venus' rotation before crossing its Roche 
radius~\citep{2024Univ...10...15M}). The~numerous 
moons orbiting the outer planets were presumably formed via two different processes. They are believed to be either formed by self-coalescence from dusty disks surrounding the protoplanets \citep{2004ApJ...614..497G}, or~by capture from the exterior parts of the system, a process that can be assisted by the chaotic dynamics of the three-body problem \citep{2003Natur.423..264A}. The~latter scenario is only viable if the phase density of such random and freely roaming minor planets is sufficiently high. The stability of such captured configurations against external perturbations has been studied both for wide stellar pairs \citep{2012MNRAS.421L..11M} and for satellites of extrasolar giant planets \citep{2006MNRAS.373.1227D}. The very population of freely roaming bodies available for capture is continually replenished by planetesimals scattered out of chaotic zones and by planets ejected during the instability of packed young systems \citep{1975AJ.....80..145W, 2007ApJ...661..602F, 2015ApJ...799...41M, 2020AstL...46..774D}. The same dynamical processes that build and rearrange moon systems also operate on planets that are themselves ejected from their birth systems: a planet can carry its satellites with it into interstellar space, or acquire new ones by capture, so that a moon need not remain bound to a star in order to exist. It is such planet--moon systems, detached from any host star, that are the subject of this paper.

Solivagant planets (also called free-floating, rogue, nomadic, interstellar isolated, etc., in the literature) are probably numerous, but their true spatial density is hard to determine from observation, because of the intrinsic faintness as sources of electromagnetic radiation. {Deep imaging surveys of young clusters show that the stellar and substellar initial mass function extends smoothly into the planetary-mass domain, implying a substantial population of isolated planets \citep{2012ApJ...754...30P}.} They are called planetary mass objects (PMO) in the context of young cluster population studies. {More recently, a particularly rich concentration of such objects, including candidate Jupiter-mass binary pairs, has been proposed in the Trapezium cluster of the Orion nebula and star forming region \citep{2023arXiv231001231P}, although this evidence is yet to be confirmed.} The Trapezium cluster is exceptionally
young (age $\sim$1 Myr), which makes it an excellent target for PMO detection. Planets with masses below the deuterium burning limit of $\sim$13 $M_{\rm Jup}$ \citep{boss2007trans, Spiegel_2011} relatively quickly cool by thermal radiation and become practically invisible with time. In nearby young clusters and stellar associations, their temperature may still be above 800 K, which is high enough to be visible in the mid-infrared range. Therefore, most of the known PMOs have been detected via infrared spectroscopy and photometry in nearby associations \citep{2000MNRAS.314..858L, 2006MNRAS.373L..60L, 2009MNRAS.392..817W, 2012ApJ...756...24S, 2017ApJS..228...18G, 2021MNRAS.503.2265L}.

What happens to these young PMOs after the initial and relatively brief star formation stage? Theoretical and observational evidence suggests that gravitationally bound stellar clusters are destroyed or partially dissolved on time scales of $10^7$--$10^8$ yr as a consequence of internal encounters and the external Galactic tidal potential. The unbound young associations and moving groups, which may account for a large fraction of new stars, blend into the field even faster because of the intrinsic expansion and differential tidal forces. The nomadic planets in star forming 
regions become mixed with the general Galactic field. The short cooling times preclude the regular detection options via electromagnetic radiation, but these solivagant planets can still be stochastically detected by the gravitational microlensing technique. In the groundbreaking paper about microlensing events from Jupiter-mass objects \citep{2011Natur.473..349S}, the rate of such cold PMOs was estimated at two planets per each main-sequence star in the Milky Way. This estimate was later reassessed down to 0.25 massive planets per one main-sequence star \citep{2017Natur.548..183M}. With this reduced frequency, we still expect a total of $\sim$20 billion solivagant planets in the Galaxy, with the nearest one expected at a distance of $\sim$1 pc.

\begin{figure}[H]
\includegraphics[width=10.0 cm]{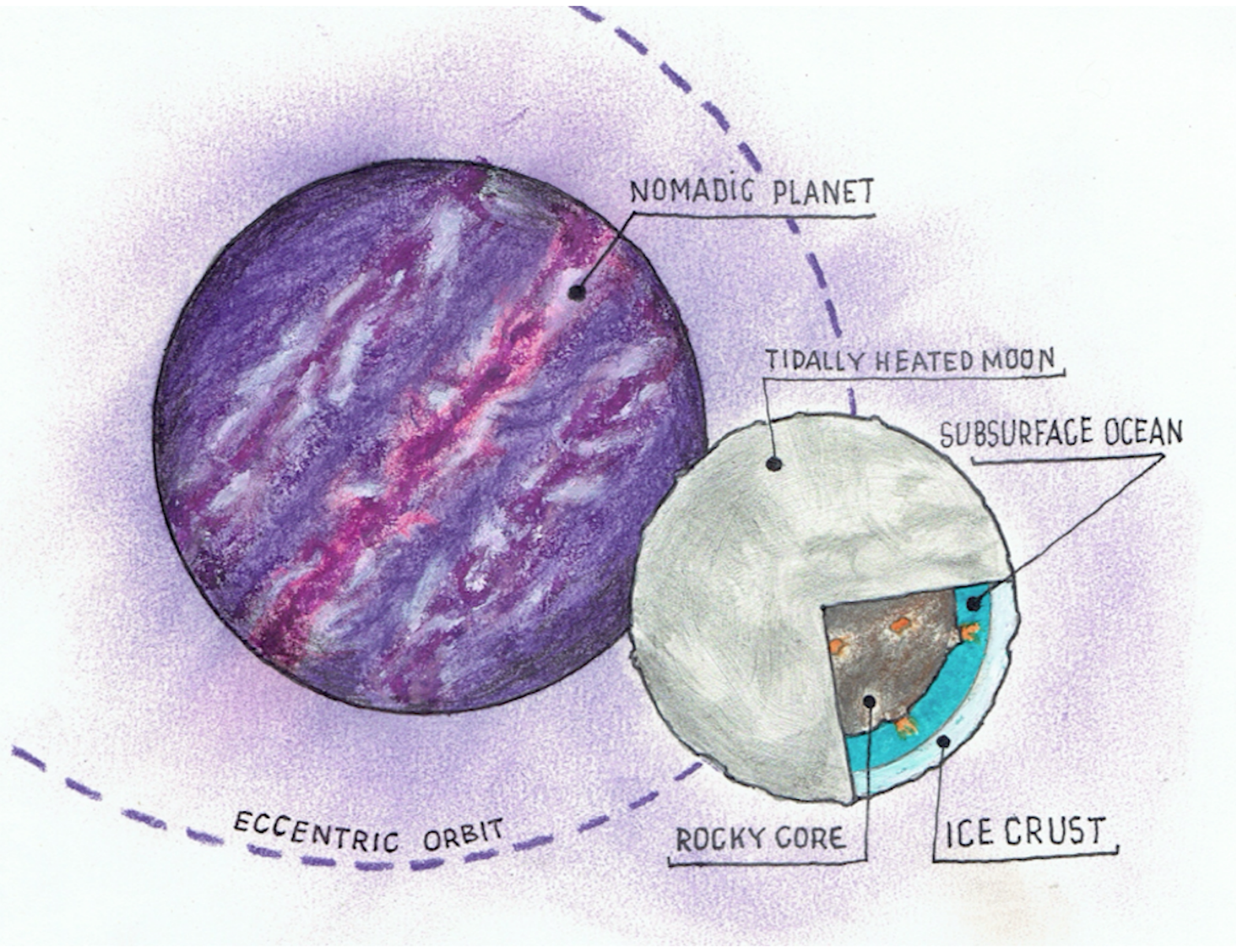}
\caption{A hand 
 drawing illustrating the configuration investigated in this paper. An icy moon orbits a solivagant planet freely traveling in the interstellar space. The cut-out shows the main strata of the moon's composition (out of scale): a rocky core, a subsurface ocean, and a thick ice crust. The core is constantly heated by the tidal dissipation fueled by the planets gravitational pull supporting hydrothermal vents at the ocean's bottom. \label{fig1}}
\end{figure}

The central premise of this paper is that a solivagant planet accompanied by a moon can act as a self-heated, self-contained habitat for life, entirely independent of any external star. The energy source is tidal: the dissipation of orbital, librational, and rotational energy inside the moon keeps a layer of liquid water warm beneath an insulating ice crust for geologically long times (Figure~\ref{fig1}). The two coupled channels that supply this heat are quantified: the circularization of an eccentric moon orbit (Section~\ref{sec:circ}) and the despinning of the planet's primordial rotation (Section~\ref{sec:spindown}). The resulting fluxes are comparable to those that sustain the subsurface oceans of Enceladus and Europa (Section~\ref{sec:ocean}). We then argue that such lightless, high-pressure oceans are the environments in which terrestrial microbial life is known to thrive (Section~\ref{sec:life}), and that a rogue planet carrying such a biosphere, if later captured into a young star-forming region, could seed newly formed planetary systems with living material (Section~\ref{sec:panspermia}).

The possibility that a moon of a rogue planet could sustain liquid water has been examined before, but from a distinctly different angle. \citet{Avila2021} and \citet{Roccetti2023}, and most recently \citet{Dahlbudding2026}, modelled exomoons that maintain \emph{surface 
} liquid water by trapping tidal heat under a thick, optically opaque atmosphere---CO$_2$-dominated in the earlier studies and, because CO$_2$ is prone to condensation and atmospheric collapse at these low temperatures, H$_2$-dominated in the latest work, where the collision-induced absorption of molecular hydrogen supplies the greenhouse opacity. The habitability of these worlds therefore hinges on a low-mass moon forming and retaining a massive, low-mean-molecular-weight envelope against escape over gigayears, an assumption that remains open \citep{Dahlbudding2026}. The present work differs in two respects that we regard as its principal contributions. The planet's spin energy, $\sim\!10^{32}$~J, is identified as a large and long-lived reservoir that the atmosphere-focused models, which take the orbital heating rate as an external input from population-synthesis dynamics, do not account for. Second, our habitat requires no atmosphere at all: the liquid water is confined to a subsurface ocean beneath an insulating ice crust, exactly as in the icy moons Europa and Enceladus with which we are already familiar \citep{2016JGRE..121.1378N}. Habitability is set by the tidal heat budget and the thermal balance of the ice shell rather than by the uncertain retention of a gaseous envelope. {The aim is a concept-level, order-of-magnitude feasibility assessment rather than a detailed dynamical or geochemical model. The emphasis is on the physical plausibility of the mechanism and flagging the biological and capture-related steps, which will need a dedicated study.}

\section{Timescales of Orbit Circularization and the Tidal Heating of a Moon}
\label{sec:circ}

Consider a moon of mass $M_s$ and radius $R_s$ in an orbit of semi-major axis $a$ and eccentricity $e$ around a rogue planet of mass $M_p$ and radius $R_p$. The mean orbital motion is 
\begin{equation}
n = \sqrt{\frac{G(M_p+M_s)}{a^3}},
\label{eq:n}
\end{equation}
where $G$ is the gravitational constant. As long as the orbit is eccentric, the periodically varying distance and the associated optical librations force a time-dependent tidal bulge in the moon, whose viscoelastic relaxation dissipates mechanical energy into heat. The theory of such bodily tides and the resulting secular evolution of the orbit dates back to \citet{1880RSPT..171..713D}, \citet{1955ZA.....36..245G}, and \citet{1964RvGSP...2..661K}, and has been developed into the frequency-dependent, rheology-based formulation used in modern studies of exoplanet and exomoon heating \citep{2012ApJ...746..150E, 2018ApJ...857..142M, 2023A&A...672A..78M}. To the lowest order in eccentricity, the volume-averaged rate of tidal dissipation in the moon is \citep{1978Icar...36..245P}
\begin{equation}
\dot{E}_{\rm tide} = \frac{21}{2}\,\frac{k_2}{Q}\,\frac{G M_p^2 R_s^5}{a^6}\, n\, e^2,
\label{eq:heat}
\end{equation}
where $k_2$ is the degree-2 potential Love number of the moon and $Q$ is its tidal quality factor. The lumped parameter $k_2/Q$ encapsulates the rheology of the body; we stress, following \citet{2012CeMDA.112..283E} and \citet{2019CeMDA.131...30B}, that $k_2/Q$ is not a constant but a strongly frequency-dependent tidal quality function determined by the Maxwell (or Andrade) response of the mantle, so that Equation~(\ref{eq:heat}) should be regarded as an order-of-magnitude estimate at a representative tidal frequency.

The same dissipation drains the orbital eccentricity. Tides raised in the moon damp the eccentricity on the characteristic timescale (In the high-eccentricity regime, tidal evolution of eccentricity becomes complex and rheology-sensitive, M. Efroimsky 2026, 
 priv comm.)
\begin{equation}
\tau_e \equiv \left|\frac{e}{\dot e}\right| = \frac{2}{21}\,\frac{Q}{k_2}\,\frac{M_s}{M_p}\left(\frac{a}{R_s}\right)^5 \frac{1}{n},
\label{eq:taue}
\end{equation}
after which the heating (\ref{eq:heat}) asymptotically tends to zero unless the eccentricity is episodically re-excited by an external perturber or a mean-motion resonance with a sibling moon.

As a concrete benchmark we adopt a Neptune-mass rogue planet \mbox{($M_p = 1.02\times10^{26}$~kg,} $R_p = 2.46\times10^{7}$~m) with a Moon-mass, Moon-sized satellite ($M_s = 7.3\times10^{22}$~kg,\linebreak   $R_s = 1.74\times10^{6}$~m) of rocky rheology, $k_2 = 0.024$, $Q = 100$. For an orbit at $a = 10\,R_p$ ($P_{\rm orb} = 3.4$~d) and $e = 0.05$, Equation~(\ref{eq:heat}) yields $\dot E_{\rm tide} \approx 7\times10^{12}$~W, corresponding to a surface heat flux of $\approx 0.18$~W~m$^{-2}$. This is intermediate between the endogenic outputs of Enceladus ($\sim$$10^{10}$~W) and Io ($\sim$$10^{14}$~W), and comfortably exceeds the mean radiogenic flux of the Moon. The eccentricity-damping time from Equation~(\ref{eq:taue}) is $\tau_e \approx 2\times10^{7}$~yr at this separation, lengthening to $\sim$$2\times10^{9}$~yr at $a = 20\,R_p$. Thus, a moon that retains even a modest eccentricity excited, for example, by an outer moon, or is trapped in a resonance that sustains it, can be tidally heated at Enceladus-to-Io levels for a substantial fraction of the Galactic age.

{So far the moon's rotation has been treated implicitly. A tidally evolved moon is expected to be captured in the synchronous ($1\!:\!1$) spin--orbit resonance, with its rotation phase-locked to the orbital motion, or a higher-order spin--orbit state, such as $3\!:\!2$ or $2\!:\!1$. Even the Moon with its current eccentricity 0.055 could have been captured into the 3:2 resonance \citep{2013MNRAS.434L..21M}. On an eccentric orbit, the rotation of a synchronous satellite is not perfectly uniform, as the moon undergoes a \emph{forced} longitudinal libration whose shape and amplitude are governed by the combination of the tidal torque and the triaxial (permanent-figure) torque, and hence by the orbital eccentricity acting on the moon's triaxial figure \citep{2016MNRAS.456..665M}. These forced librations continuously reorient the tidal bulge and form part of the same time-dependent deformation that drives the dissipation of Equation~(\ref{eq:heat}). To the lowest order in eccentricity adopted here, their contribution is subsumed into the $e^2$ scaling of the heating rate. A detailed partition of the dissipated power between the radial (eccentricity) tide and the librational tide would require the full frequency-dependent, rheology-based treatment of bodily tides and is beyond the scope of the present study.}

\section{Heating from the Planet's Spin-Down}
\label{sec:spindown}

A newly detached rogue planet is expected to rotate rapidly, retaining the primordial angular momentum acquired during accretion. The tidal bulge that the moon raises on the planet lags the sub-satellite point whenever the planet's spin $\Omega_p$ differs from the orbital motion $n$, producing a secular torque
\begin{equation}
\mathcal{N} = \frac{3}{2}\,\frac{k_{2,p}}{Q_p}\,\frac{G M_s^2 R_p^5}{a^6}\,\mathrm{sgn}(\Omega_p - n),
\label{eq:torque}
\end{equation}
which despins the planet and transfers its rotational energy partly into the moon's orbit and partly into heat dissipated inside the planet. The reservoir is large: for our Neptune analog, rotating at its present rate ($P_{\rm rot} = 16.1$~h), the rotational kinetic energy is $E_{\rm rot} = \tfrac{1}{2}C\Omega_p^2 \approx 8\times10^{31}$~J, where $C \approx 0.23\,M_p R_p^2$ is the polar moment of inertia. Released over $1$~Gyr, this corresponds to an average power of $\sim$$3\times10^{15}$~W, {roughly two orders of magnitude larger than the Earth's total internal heat loss of $\approx 44$--$47$~TW \citep{1993RvGeo..31..267P, 2012RvGeo..50.3007D}}. {Both reservoirs scale steeply with the mass of the primary, the rotational energy as $E_{\rm rot}\propto M_p R_p^2\,\Omega_p^2$ and the moon's tidal dissipation at least as $\dot E_{\rm tide}\propto M_p^2$ (Equation~\ref{eq:heat}). A Jupiter-mass rogue planet, for example, carries a rotational reservoir of $\sim$$3\times10^{34}$~J, several hundred times that of the Neptune analog adopted here, with still larger values for super-Jupiters. The Neptune-mass benchmark is therefore conservative, and the available heating only grows for the more massive free-floating planets, which are also the ones most accessible to direct imaging.}

The importance of this channel for the moon is indirect but decisive. While the planet spins super-synchronously, the torque~(\ref{eq:torque}) pushes the moon outward and can pump its eccentricity through the same tidal interaction, replenishing the reservoir that powers the eccentricity tides of Section~\ref{sec:circ}. The despinning proceeds on the timescale $\tau_{\rm spin} = C\,\Omega_p/\mathcal{N}$. {Because this torque scales as $M_s^2$, a low-mass satellite is comparatively inefficient at braking the planet: for the Moon-mass satellite and Neptune-mass primary adopted here, and for the large tidal quality factors expected of an ice giant, $\tau_{\rm spin}$ can be comparable to or longer than the age of the Universe. A sufficiently small moon therefore cannot drive its primary to the doubly synchronous end state, in which the eccentricity the heating would be extinguished. Depending on the initial planetary spin and the mass ratio, the system is instead left with a perpetually super-synchronous planet, or the moon is captured into a higher spin--orbit commensurability \citep{2025Univ...11..309M}. The planet thus keeps spinning super-synchronously, the orbital eccentricity is continually re-excited through the torque~(\ref{eq:torque}), and the tidal heating is sustained rather than quenched by circularization---the dynamical condition required for the subsurface ocean to persist over geological time. The earliest and most vigorous epoch of heating nonetheless coincides with the planet's initial, fastest~rotation.}

\section{Keeping the Liquid Water Under the Ice Shield}
\label{sec:ocean}

For the tidal heat of Sections~\ref{sec:circ} and \ref{sec:spindown} to be biologically relevant, it must maintain a layer of liquid water beneath an insulating ice crust in the absence of any stellar irradiation. In steady state, the endogenic flux $F = \dot E_{\rm tide}/(4\pi R_s^2)$ is carried outward through the ice shell of thickness $D$ by conduction, so that $F \simeq k_{\rm ice}\,(T_b - T_s)/D$, where\linebreak   $k_{\rm ice}\approx 2$--$3$~W~m$^{-1}$~K$^{-1}$, $T_b \approx 273$~K is the temperature at the ice--water interface, and $T_s$ is the cold surface temperature radiatively fixed near a few tens of kelvin. The equilibrium shell thickness is therefore
\begin{equation}
D \simeq \frac{k_{\rm ice}(T_b - T_s)}{F}.
\label{eq:shell}
\end{equation}
For the benchmark flux $F\approx 0.18$~W~m$^{-2}$ derived in Section~\ref{sec:circ}, Equation~(\ref{eq:shell}) gives $D\sim$ a few kilometers, thin enough to be geologically plausible and to permit the cryovolcanic exchange seen on Enceladus. A moon in this regime can sustain a global subsurface ocean, insulated from the frozen exterior, for as long as the eccentricity---and hence the heating---is maintained. The habitable lifetime is thus set not by stellar irradiation but by the tidal circularization time $\tau_e$ of Equation~(\ref{eq:taue}) and by any resonant mechanism that resupplies the orbital eccentricity.

It is worth emphasizing that this mode of habitability dispenses altogether with the thick atmosphere that surface-water models of free-floating-planet moons must invoke. Whereas \citet{Avila2021}, \citet{Roccetti2023}, and \citet{Dahlbudding2026} keep water liquid at the \emph{surface} and therefore require the moon to retain a massive CO$_2$- or H$_2$-dominated envelope whose greenhouse or collision-induced opacity traps the tidal heat, the ocean considered here is sealed by its own ice lid and needs no gaseous blanket. The resulting configuration is that of the familiar icy satellites of the outer Solar System---a global liquid layer sandwiched between a silicate floor and an insulating ice shell \citep{2016JGRE..121.1378N}---rather than that of a warm, cloud-topped surface. It thereby sidesteps the central uncertainty of the atmospheric models, namely whether a low-gravity moon can form and hold onto a low-mean-molecular-weight atmosphere over geological times \citep{Dahlbudding2026}, and it does so while retaining the same water--rock contact and hydrothermal chemistry that make Europa and Enceladus prime astrobiological targets.

\section{Life Without Light Under Extreme Conditions}
\label{sec:life}

The habitat outlined above---a lightless, high-pressure ocean in contact with a warm, chemically reactive rocky floor---is not merely conceivable as an abode of life; on Earth it is one of the most robust and, arguably, most ancient \citep{russell1997emergence}. Terrestrial biology has repeatedly demonstrated that neither sunlight nor photosynthesis is a prerequisite for a thriving ecosystem, and the environmental conditions expected on a tidally heated moon closely map onto niches that are densely populated on our own planet.

The discovery of chemosynthetic communities at deep-sea hydrothermal vents established that entire food webs can be powered by geochemical redox energy rather than by light. Primary production in these systems is carried out by chemolithoautotrophic microbes that oxidize hydrogen, hydrogen sulfide, methane, or reduced metals delivered by the vent fluids \citep{2008NRvM....6..805M}. Especially relevant to an ice-covered moon are the alkaline, moderate-temperature systems produced by \emph{serpentinization}, the aqueous alteration of ultramafic rock, which generates hydrogen- and methane-rich fluids without any magmatic heat source. The archetype is the Lost City hydrothermal field, where carbonate chimneys vent fluids at $40$--$90^\circ$C and pH $9$--$11$ and support dense microbial biofilms fueled by $\mathrm{H_2}$ and $\mathrm{CH_4}$~\citep{2005Sci...307.1428K}. Because serpentinization is exothermic and self-sustaining wherever water reaches olivine-rich rock, the tidally fractured, water--rock interface at the base of a moon's ocean is a natural setting for the same chemistry, and indeed the same $\mathrm{H_2}$--$\mathrm{CO_2}$ redox couple has been proposed as the cradle of metabolism itself \citep{2008NRvM....6..805M}.

Independence from the surface biosphere can be even more complete. In fracture fluids nearly three kilometers below the surface, the bacterium \emph{Candidatus} Desulforudis audaxviator constitutes a single-species ecosystem that derives all of its energy from hydrogen and sulfate produced by the radiolysis of water by radioactive decay in the surrounding rock, in total isolation from the photosphere \citep{2008Sci...322..275C}. Such radiolytically and geochemically powered communities show that a biosphere can persist for geological times with no material or energetic link to a star \citep{lin2006long}. Consistent with this, the deep subsurface and the ocean interiors are estimated to hold a large fraction of Earth's total prokaryotic biomass \citep{1998PNAS...95.6578W}, most of it living without light.

The high pressures at the base of a deep ocean are likewise not an obstacle. Piezophilic (barophilic) microorganisms grow optimally at the hundreds-of-bar pressures characteristic of the deep sea, and viable communities have been recovered from the deepest oceanic trenches, beyond $10$~km depth \citep{1995ARM....49..777Y}. The adaptability of terrestrial piezophiles is remarkable~\citep{kato1998extremophiles}. On a Moon-sized satellite surface gravity is low, so even an ocean tens of kilometers deep generates basal pressures of only a few hundred bars---well within the demonstrated tolerance of terrestrial piezophiles.

While stromatolites represent some of the oldest visual evidence of life on Earth---formed by complex, photosynthetic cyanobacteria reliant on stellar radiation---the earliest origins of life likely predate these processes. Available evolutionary models suggest that the first terrestrial organisms were chemoautotrophs, deriving energy entirely from localized chemical reactions rather than sunlight. The aphotic, high-pressure, and chemically rich environments that support modern ``dark-loving'' extremophiles at hydrothermal vents and within the deep continental crust \cite{russell1997emergence, lin2006long} serve as prime analogues for the conditions of early Earth. Consequently, these environments demonstrate that the foundational mechanisms for life do not require a host star, providing a strong biological precedent for ecosystems thriving within the tidally heated subsurface oceans of solivagant moons.

Finally, the outer Solar System already offers concrete analogues. The subsurface oceans of Europa and Enceladus are the leading astrobiological targets because they combine liquid water, rock contact, and tidal heating. The detection of molecular hydrogen in the plume of Enceladus indicates ongoing hydrothermal water--rock reactions and a persistent chemical disequilibrium capable of powering methanogenic metabolism \citep{2017Sci...356..155W}. A tidally heated moon of a rogue planet would reproduce these same conditions, but powered by the internal reservoirs of Sections~\ref{sec:circ} and \ref{sec:spindown} rather than by a host star. The conclusion is that the limiting factor for such a habitat is not the availability of a suitable biochemistry but simply the maintenance of liquid water, which the tidal heating budget comfortably provides. {Two caveats temper this conclusion. First, establishing thermally and chemically permissive conditions is not the same as demonstrating that life would arise or persist there. The present argument bears on habitability, not on the existence of a biosphere. Second, sustaining a chemosynthetic ecosystem over gigayears requires the chemical disequilibrium itself to be continually replenished through ongoing serpentinization, radiolysis, and tidally driven water--rock interaction. A quantitative geochemical budget for this resupply, while plausible by analogy with Enceladus and terrestrial systems, is yet to be established.}

\section{Panspermia and Planet Recycling in Star-Forming Regions}
\label{sec:panspermia}

The scenario involving a rogue planet whose moon sustains a chemosynthetic biosphere for billions of years acquires a broader significance when the long-term Galactic history of solivagant planets is taken into account. The idea that isolated interstellar bodies could remain habitable is not new: \citet{1999Natur.400...32S} argued that an ejected Earth-mass planet could retain a dense $\mathrm{H_2}$ atmosphere and liquid-water surface on radiogenic heat alone, and the ``Steppenwolf'' analysis of \citet{2011ApJ...735L..27A} reached similar conclusions for planets warmed from below beneath an ice cover. The tidal mechanism examined here is more durable than radiogenic heating, because the reservoir is replenished by orbital and rotational dynamics rather than exhausted by radioactive decay: the planet's primordial spin energy alone, $\sim\!10^{32}$~J (Section~\ref{sec:spindown}), can sustain an Enceladus-level output for a large fraction of a Hubble time. A solivagant planet--moon system is therefore a candidate for a long-lived, mobile biosphere that physically traverses the Galaxy. {We stress that this identifies a \emph{potentially habitable} environment rather than an actual biosphere: the energy budget shows that liquid water and chemical disequilibrium can be maintained, but whether life originates and survives there over gigayears is an independent and unresolved question.}

Mobility is the essential ingredient for interstellar panspermia. Whereas the classical lithopanspermia mechanism relies on the ejection and improbable interstellar transfer of small, life-bearing rocks \citep{1988Natur.332..687M, 2004MNRAS.348...46N}, a solivagant planet transports an entire, actively metabolizing ecosystem, shielded beneath kilometers of ice from radiation and impacts, over Galactic distances and times. The decisive event is capture. Stellar clusters and associations that are still forming stars are dynamically ``sticky'': $N$-body simulations show that a non-negligible fraction of free-floating planets passing through a dispersing cluster are captured into bound orbits, occasionally at wide separations around newly formed stars~\citep{2012ApJ...750...83P}. {Two distinctions should be noted here. First, capture into the volume of a young cluster is not equivalent to capture into a stable, bound orbit around an individual star: the former is comparatively common, whereas the latter is rarer and depends sensitively on the local stellar density, the relative velocities, and the presence of additional bodies. Second, the capture process is itself dynamically violent, and the close encounters that bind the planet to a new system may also perturb the moon's orbit altering its eccentricity and semi-major axis, or strip the moon altogether.} Because rogue planets are expected to be at least as numerous as stars (Section~\ref{sec1}), the capture of a previously solivagant planet into a young planetary system is a statistically plausible outcome over the lifetime of the Galactic disk, and the same dynamical exchange has been invoked as a channel for galaxy-wide biological seeding \citep{2018ApJL...868L..12G}.

Once captured, a planet carrying a warm, biologically active moon can seed its new environment in several ways. Gravitational interactions and collisions within the crowded natal cluster can strip icy material, plume ejecta, or fragments of the moon and disperse them among the protoplanetary disks and planetesimals of the region; cometary and impact processing then delivers this material to the surfaces of nascent planets. In this ``planet-recycling'' picture the solivagant planet is not merely a passive survivor but an active vector: it manufactures and stores living or prebiotic material during its long interstellar transit and then, upon capture, injects it into a fresh generation of planetary systems. The efficiency of each step---survival of the biosphere during transit, capture into a star-forming region, and physical transfer of viable material to a target body---remains highly uncertain and merits dedicated dynamical and astrobiological study. Nevertheless, the mechanism is attractive because it circumvents the principal weakness of small-body panspermia, namely the fragility and low mass of the carriers, by using a planet-sized, self-heated, and well-shielded vessel instead.

\section{Summary}

We have argued that a solivagant planet can carry a tidally heated moon as an interstellar vessel of life, and we have quantified the relevant energy channels. Eccentricity tides in a Moon-sized satellite of a Neptune-mass rogue planet deliver $\sim\!10^{12}$--$10^{13}$~W at Enceladus-to-Io levels, on circularization timescales of $10^7$--$10^9$~yr (Section~\ref{sec:circ}); the planet's primordial rotational energy, $\sim\!10^{32}$~J, provides an additional, long-lived reservoir that pumps the moon's orbit during spin-down (Section~\ref{sec:spindown}); and the resulting flux maintains a liquid ocean beneath an ice shell only a few kilometers thick (Section~\ref{sec:ocean}).

The environment so produced is a dark, high-pressure ocean in contact with a serpentinizing rocky floor. It coincides with some of the most robust habitats known on Earth, from hydrothermal-vent and Lost City-type communities to radiolytically powered subsurface ecosystems and deep-sea piezophiles, none of which depend on sunlight (Section~\ref{sec:life}). In contrast to earlier treatments of free-floating-planet moons, which secure liquid water at the surface only by invoking a thick CO$_2$- or H$_2$-dominated atmosphere \citep{Avila2021, Roccetti2023, Dahlbudding2026}, the habitat proposed here is a subsurface ocean sealed by an ice crust and requires no atmosphere at all, closely resembling the icy moons Europa and Enceladus \citep{2016JGRE..121.1378N}; its two heating channels, moreover, are quantified separately, with the planet's rotational reservoir identified as the dominant long-term energy source. 

A rogue planet {could in principle act as a mobile, self-heated, and well-shielded habitat} that traverses the Galaxy for billions of years. If such a planet is subsequently captured into a young star-forming region---a statistically plausible event given the abundance of free-floating planets and the ``stickiness'' of dispersing clusters---it could seed newly formed planetary systems with living or prebiotic material, offering a planet-scale, ``planet-recycling'' route to panspermia that avoids the fragility of small-body carriers (Section~\ref{sec:panspermia}). Quantifying the efficiency of biosphere survival, capture, and material transfer along this pathway is a natural direction for future work. {We present the later stages of this scenario, including capture into a planetary system and the transfer of viable material to a target body, as a theoretical possibility to be tested rather than as an established mechanism of interstellar biological transport.}

\vspace{+6pt}


\funding{{This 
 research received no external~funding.} 
}

\dataavailability{The simulation inputs and results discussed in this paper are available upon reasonable request to the corresponding {author.} }

\acknowledgments{{The author 
thanks Michael Efroimsky for inspiring discussions on the topic of this paper and for sharing his insight into the theory of~tides, and three anonymous referees for the constructive and focused reviews.}}

\conflictsofinterest{{The author declares no conflict of interest.}
}


\begin{adjustwidth}{-\extralength}{0cm}

\reftitle{References}

\PublishersNote{}
\end{adjustwidth}

\end{document}